\documentclass[%
 reprint,
 amsmath,amssymb,
 prl
]{revtex4-2}

\usepackage[paperwidth=210mm,paperheight=297mm,centering,hmargin=2cm,vmargin=2.5cm]{geometry}
\usepackage{dcolumn}
\usepackage{bm}
\usepackage{hyperref}
\usepackage[mathlines]{lineno}
\usepackage{amsmath}
\usepackage{amssymb}
\usepackage{graphicx,bbm,mathrsfs}
\usepackage{nicefrac}
\usepackage{slashed}
\usepackage{bbm}

\usepackage{empheq}
\usepackage{tikz}
\usepackage{tcolorbox}
\usepackage{xcolor}
\usepackage{tensor}

\newcommand{\be}{\begin{equation}}
\newcommand{\ee}{\end{equation}}
\newcommand{\bea}{\begin{eqnarray}}
\newcommand{\eea}{\end{eqnarray}}

\newcommand{\A}{A}
\newcommand{\B}{0}
\newcommand{\f}{\psi}
\newcommand{\g}{\varphi}
\newcommand{\s}{\sigma}
\renewcommand{\S}{s}

\begin{document}

\title{A Black Hole Effective Field Theory for Holographic Fluids}

\author{Sergio Barbosa}
 \email{sergio.barbosa-junior@unesp.br}
\affiliation{IFT - UNESP \&  ICTP South American Institute for Fundamental Research, \\
 {R. Dr. Bento Teobaldo Ferraz 271, S\~ao Paulo,  2019-032 SP, Brazil}}

\author{Sylvain Fichet}
 \email{sylvain.fichet@unesp.br}
\affiliation{IFT - UNESP \&  ICTP South American Institute for Fundamental Research, \\
 {R. Dr. Bento Teobaldo Ferraz 271, S\~ao Paulo,  2019-032 SP, Brazil}}

\begin{abstract}

 In holography, bulk black holes correspond to configurations of a fluid in the dual strongly-coupled theory. 
We show that the well-known effective field theory (EFT) of black holes becomes,  when implemented in the holographic framework,  a computational toolkit to explore the non-dissipative properties of the holographic fluid. Moreover, information on bulk black hole themselves, such as dynamical stability, can  be inferred from the study of the  fluid. 
We exhibit a variety of clear-cut results obtained through this EFT technique,  both for planar and spherical horizon geometries. 


\end{abstract}

\maketitle

\section{Introduction \label{se:Intro}}

The landscape of holographic correspondences, including AdS/CFT and its generalizations,  establishes a profound connection between two fields of physics: gravity and
strongly-coupled gauge theories.  A fascinating entry of the holographic dictionary is that black holes are dual to fluids, also called ``plasmas'' in this context. That is, a horizon residing in the bulk of the ($d+1$)-dimensional spacetime $ {M}$  corresponds to a configuration of a perfect fluid  in the $d$-dimensional theory, which is defined on a timelike part of the boundary denoted $B\in\partial {M}$.  

This entry of the correspondence is anything but abstract. It  arises  through very concrete calculations,  both in AdS$_{d+1}$/CFT$_{d}$ and beyond. 

The correspondence between black hole and fluid was recognized in seminal AdS/CFT papers such as \cite{Policastro:2001yc,Policastro:2002se,Policastro:2002tn,Janik:2005zt}, in which certain properties of the dual fluid were computed. A systematic one-to-one mapping between slowly-varying horizons  and fluid dynamics  was later established in \cite{Bhattacharyya:2007vjd} at the perturbative level, using an effective field theory (EFT) approach in the regime of long wavelengths. 
The long-wavelength EFT of the  fluid/gravity correspondence  has been further studied in AdS  and sometimes beyond, see e.g. \cite{Baier:2007ix,Natsuume:2007ty,Bhattacharyya:2008xc,Myers:2008yi,Haack:2008cp,deBoer:2008gu,Banerjee:2008th,Herzog:2008he,Buchel:2008vz,Kanitscheider:2009as,Son:2009tf,Buchel:2009tt,Herzog:2011ec,Compere:2011dx,Heller:2011ju,Landsteiner:2011iq,Landsteiner:2012kd,Adams:2013vsa,Finazzo:2014cna,Haehl:2015foa}, and 
\cite{Rangamani:2009xk,Hubeny:2011hd} for reviews.



In this work, we present  a different EFT approach to holographic fluids, that is orthogonal to the long-wavelength EFT.\,\footnote{The approximations schemes developped  in \cite{vonGersdorff:2010ht} and \cite{Jarvinen:2024vdi,Jarvinen:2026her} are also unrelated to our EFT. } 
The focus of our EFT is solely on the {non-dissipative} properties of the fluid.

The  
overarching idea 
is that a bulk black hole horizon $H$, when viewed remotely from the boundary ${B}$, can be substituted by a much simpler effective source, denoted $T$. 
Formally, the exact holographic action on $B$ can be computed through an EFT at large values of  ${\rm dist}(H,B)$,  where $T$ reconstructs the effect of $H$ order-by-order in a derivative expansion.

Note that this reasoning is in direct analogy with the point-particle EFT routinely applied to spherical black holes
\cite{Goldberger:2004jt, Goldberger:2005cd,Porto:2016pyg,Hui:2020xxx,Ivanov:2022hlo, Barbosa:2025uau, Kosmopoulos:2025rfj}. Just like a spherical black hole is viewed from far away as a point source, the bulk black hole $H$ is viewed as a (possibly extended) effective  source $T$  living in the horizonless curved background. 

In this letter, we introduce  the black hole EFT of holographic fluids and present  three applications.








\section{Spacetime Background and Effective Action}

We consider a spacetime  with dimension $D=d+1$, generated by the gravitational action $S+S_{\B}$
with 
\begin{align}
 {S}&=
\int_{M} \sqrt{g}
\Bigl(\frac{R}{2\kappa_D^2}
-\frac{1}{2}(\partial_{M}\Phi)^{2}
-V(\Phi)+{\cal L}_{\rm m}
\Big),
\label{eq:S_bulk}
\\ 
    {S}_{\B} & = -
\int_B  \,\sqrt{ g_\B}\,
\bigl(V_{\B}(\Phi)+\Lambda_{\B}-\kappa_D^{-2}K + {\cal L}_{{\rm m},0} \bigr)\,.
\label{eq:S_boundary}
\end{align}
Here $S$ is the bulk action and $S_\B$ describes a $(d-1)-$ brane  on which spacetime ends (i.e. a wall). 
The bulk and boundary metrics are respectively denoted by $g$ and $g_0$.  

In the bulk action,  $R$ is the curvature scalar and $\kappa_D^{-2}=M^{D-2}$ with $M$ the $D$-dimensional Planck scale.  
$\Phi$ is a scalar field whose bulk potential $V(\Phi)$ is left unspecified. Crucially, the choice of the $V(\Phi)$ potential controls the geometry of ${M}$.

The boundary action $S_\B$ supports a tension $\Lambda_{\B}$ and a localized potential $V_{\B}(\Phi)$, that stabilizes the scalar to its vev $\bar\Phi_0$.  $K$ is the extrinsic curvature scalar forming the Gibbons-Hawking-York boundary term. The  ${\cal L}_{\rm m}$ and ${\cal L}_{{\rm m},0}$  encode probe matter fields living respectively in $M$ and $B$.
 

Solutions of the bulk field equations from \eqref{eq:S_bulk}, are denoted by $\bar g$, $\bar \Phi$, and constitute the background $M$. The fluctuations are denoted 
 $g=\bar g+h$, $\Phi=\bar \Phi+\phi$.

The holographic theory on the boundary $B$ is defined by integrating out the bulk degrees of freedom living in $M$. All information is contained in the holographic action $\Gamma_\B$, that is defined as 
\be
e^{ {i {\Gamma_\B} }}  = 
\int_{ \rm bulk }    {\cal D}[{ \rm fields}] \,  e^{ {i { S_M}+S_\B} } \,  \label{eq:Gamma_B}
\ee
with $S_M=S[\bar g +h, \bar \Phi +\phi,{\rm matter}]$. 
The field integral is  on the spacetime fluctuations $h,\phi$ and on any  matter fields living on $M$.

Choosing  the $g_0$ metric to be dynamical (i.e. satisfying a Neumann condition on $B$ see e.g. \cite{Compere:2008us, Fichet:2021xfn}), the holographic theory contains $d$-dimensional gravity. The corresponding classical field equation takes the form 
\be
R^{\mu\nu}_0-\frac{1}{2}g_0^{\mu\nu} R_0 = \kappa_d^{2} (T^{\mu\nu}_{\rm vac}+T^{\mu\nu}_0+T^{\mu\nu}_{\rm fluid}+\ldots)\,, \label{eq:Effective_EE}
\ee
where  $T^{\mu\nu}_{\rm vac}$ is a  universal vacuum contribution, $T^{\mu\nu}_0$ is the  stress tensor of possible brane-localized matter and the ellipses includes higher-order terms that can be safely neglected (see \cite{Shiromizu_2000,   Fichet:2022ixi,Fichet:2022xol, Fichet:2023dju}, and also \cite{Verlinde:1999fy,Gubser:1999vj,Hawking:2000kj,Duff:2000mt,Giddings:2000mu,deHaro:2000wj}).  

The crucial piece  is  $T^{\mu\nu}_{\rm fluid}$, which describes a perfect fluid  existing whenever 
 the bulk of $M$ contains a black hole.  
 This is the holographic correspondence between fluid and gravity, seen here  at the  level of the background. 
 
The above derivation of $T^{\mu\nu}_{\rm fluid}$ is  a  convenient braneworld-type approach that holds for any  bulk geometry. In AdS, it is possible to connect it to the holographic renormalization formalism \cite{Skenderis:2002wp} when sending $B$ to $\partial$AdS.


\section{An EFT for Holographic Fluids}


The principle of our EFT  is  to substitute the background $M$, featuring a  horizon $H$, for  the same background  without horizon, denoted $ {N}$, but supporting an effective bulk source $T$. The deformation of $N$ caused by $T$ is treated perturbatively. The metric and scalar profiles of $N$ are denoted $\hat g, \hat \Phi$. 


At the level of the holographic effective action $\Gamma_\B$,  our EFT is formalized as follows:  
\begin{align}
e^{ {i \Gamma_\B^{\rm EFT} }}  
& = 
\int_{\rm bulk }  {\cal D}[{\rm fields}]    e^{ 
{i { S}_{ {N}} + i S_0 + i{ S}_{T} }}\,,
\label{eq:EFT_def}
\end{align}
with $S_N=S[\hat g +h, \hat \Phi +\phi,{\rm matter}]$.
The action ${ S}_T$ encodes the effects of  the bulk black hole  as viewed from $B$. 
${ S}_T$  contains a linear part and  a series of higher order local  operators encoding the response of the bulk black hole to external fields,  
\be
{ S}_T = h_{AB} T^{AB} +\phi J  + \sum_n \lambda_n {\cal O}_n [h_,\phi, {\rm matter}]\,. 
\label{eq:S_T}
\ee
Both $(T^{AB},J)$ and the higher-order coefficients $\lambda_n$ are determined  by matching the  observables between $\Gamma_\B^{\rm EFT} $ and $\Gamma_\B $. We recall that the structure of $\eqref{eq:S_T}$ is analo\-gous to the point-particle EFT for spherical black holes.
By construction, the action \eqref{eq:S_T} only encodes non-dissipative effects, which constitutes an intrinsic limitation of our EFT.



Our EFT crucially relies on spacetime perturbation theory.  
We introduce the conformal rescaling $ d\hat s^2 \equiv e^{2\A(z)}  d\tilde s^2 $ such that the background $N$ rescales  to flat space.
 Assuming configurations that are static and invariant under $SO(D-2)$ spatial rotations, we can write the rescaled line element $d\tilde  s^2=(\eta_{AB}+\tilde h_{AB})dx^A dx^B$ as   \begin{align}
 d\tilde s^2 =    - (1 - \f) dt^2 &+ (1 + \g)dx_i dx^i +  (1 + \s) dz^2  \,. \label{eq:ds2_pert}
\end{align} 
We used the gauge freedom to set $\Tilde{h}_{ij} = \g \, \delta_{ij}$ and $\Tilde{h}_{i z} = 0$. The fields $\f,\g,\s$, together with $\phi$, define the most general bulk perturbations in this work.   

The  background metric for the boundary $B$  is taken to be flat and static (upon tuning of $\Lambda_0$) and localized at $z=z_0$. At the level of fluctuations, in addition to the values of $\f$, $\g$ on $B$, the fluctuation $\zeta(x^\mu)$ around  $z_0$ must also be taken into account, which amounts to a scale fluctuation of $g_0$.   As a result, the induced metric is
\begin{align}
    d\Tilde{s}_0^2 &= -(1 - \gamma) dt^2 + (1 + \chi) dx_i dx^i\,, \label{eq:brane_metric}\\
    \gamma &= \f_0 - 2 \A_0^\prime \zeta\,, \quad \quad \chi = \g_0 + 2 \A_0^\prime \zeta\,.
\end{align}



The linear part of $S_T$ generates $T^{\mu\nu}_{\rm fluid}$ in the EFT.
The general result for $T^{\mu\nu}_{\rm fluid}$, expressed in spherical coordinates for which
$T^{\mu\nu}_{\rm fluid}= {\rm diag}(\rho, P_r,  P_\perp ,  P_\perp, \ldots  ) $, is
\begin{align}
\kappa_d^2\,\rho &= - \frac{d-2}{2}\Big(\partial_r^2 + \frac{d-2}{r}\partial_r \Big) \chi \nonumber \\
 \kappa_d^2\,P_r &=-\frac{d-2}{2}\Big(\frac{1}{r}\partial_r(\gamma - (d-3)\chi) + \partial_t^2 \chi \Big)  \nonumber
 \\
 \kappa_d^2\, \Delta P &= \frac{1}{2}\Big(\partial_r^2 - \frac{1}{r}\partial_r \Big)(\gamma - (d-3)\chi)\,, \label{eq:T_fluid_EFT}
\end{align}
 where $\Delta P = P_r - P_\perp$.

 Finally, regarding the effective source $(T^{AB},J)$, we assume staticity and restrict to $J=T_{ij}=0$. Conservation $\nabla_A T\indices{^A_B} = 0$  implies that the energy density $T_{00}$  relates to the normal stress $T_{zz}$ as 
\begin{equation}
 T_{zz}^\prime + (D-3) \A^\prime T_{zz} = - \A^\prime T_{00}\,.\label{eq:conservation1}
\end{equation}
Note that when $T_{00}\propto \delta(z-z_T)$, $T_{zz}$ takes the form of a step function in $z$, just like a wall ensuring that the source remains pinned at a given $z$.




\section{Application 1: Spherical Deformations in AdS}

As a first application of our EFT, we classify some spherical configurations, requiring $h_{AB}=h_{AB}(r)$ and $h_{AB}\to0$ for $r\to\infty$. Depending on cases, a microscopic completion, i.e. an exact solution for the  corresponding black object,  is either known or unknown.

 As a warm-up, we focus on perturbations that are constant in $z$, i.e. $\Tilde{h}_{AB}^\prime = 0$. The simplest source satisfying \eqref{eq:conservation1} is
\be    {T}_{00} =-(D-3)T_{zz} \propto \, \delta^{(D-2)}(\vec{x})\,, 
\ee
while other components vanish.  Solving the field equations, we find $\s=\phi= \zeta=0$ and
\begin{align}
\f & \propto \frac{(D-4)}{r^{D-4}}\,,\quad \g \propto \frac{1}{r^{D-4}}\,,  
\end{align}
for any $D>4$. These solutions of the EFT reproduce perfectly black strings solutions at large $r$, expressed in isotropic coordinates. 

This    ``line EFT'', provides a  consistency check of our whole formalism. It exhibits some remarkable features and is certainly interesting to study black strings. 
However, it is not particularly instructive regarding the holographic fluid, since 
$T^{\mu\nu}_{\rm fluid}$ is merely  a point source in this case.

\begin{figure}[t]
    \centering
\includegraphics[width=1\linewidth,trim={1cm 6.5cm 1cm 4cm},clip]{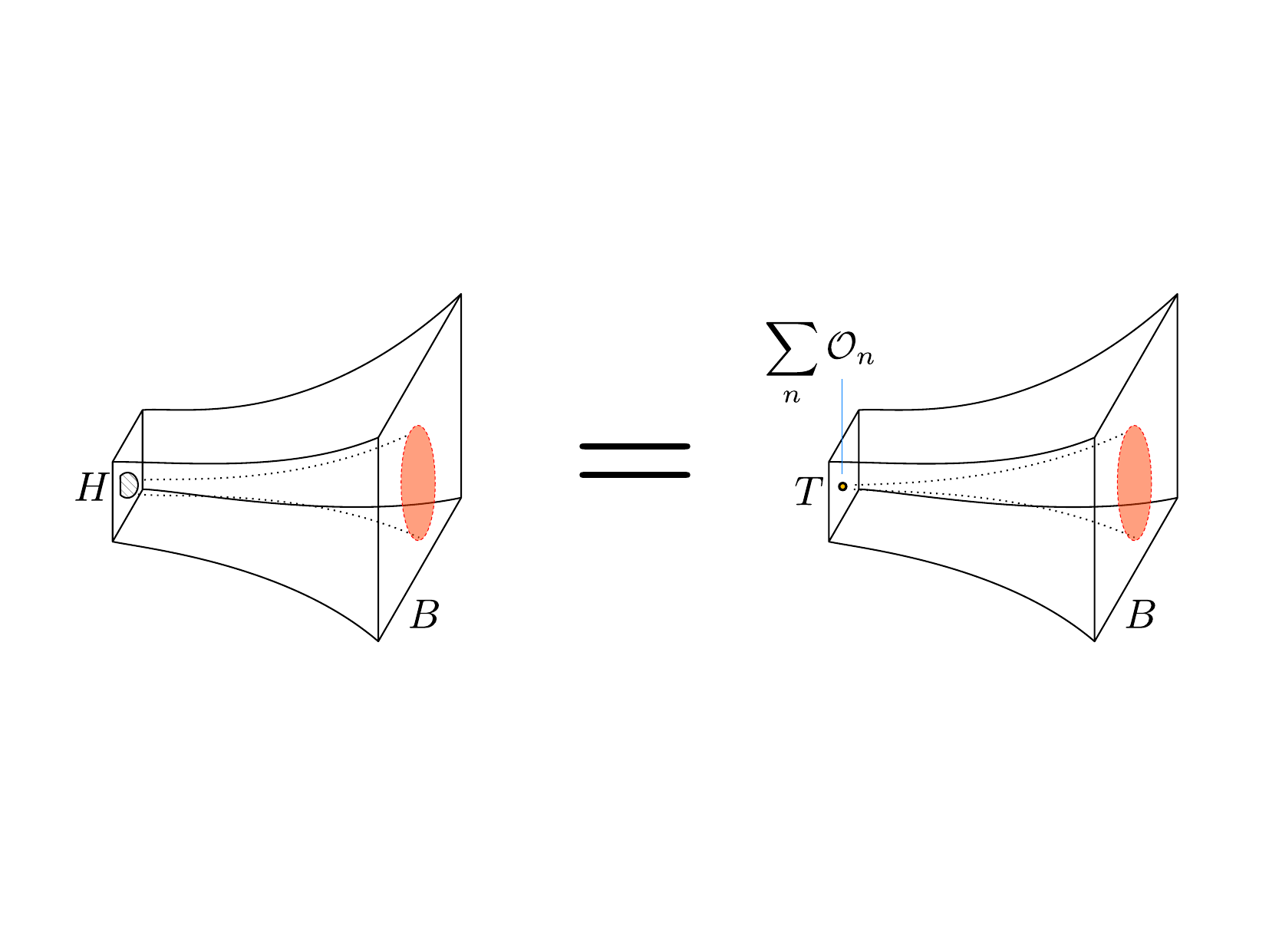}
         \caption{ \label{fig:PPEFT}  \textbf{The point particle EFT for holographic fluids}. From the viewpoint of the boundary  $B$, the bulk black hole  ${H}$ is approximated as a point source $T$ with suitable properties. Both lead to a  spherical configuration of the holographic fluid. $T$ supports 
         a series of local operators encoding the deformability properties  of ${H}$.  
    }
  \end{figure}

Our main focus is on   spherical deformations that produce a $T^{\mu\nu}_{\rm fluid}$ that is regular at $r=0$, such as the point bulk source 
\begin{align}
T_{00} = m \, \delta^{(d-1)}(x^i-x_T^i) \delta(z-z_T)\,,
\end{align}
 with $T_{zz}$ satisfying the conservation relation \eqref{eq:conservation1}.
We focus on  $N =$ AdS$_{d+1}$ with radius $\ell$. The stress $T_{zz}$ that fixes the source can be viewed as the  effect of an IR wall at $z_{\rm IR}$, with $z_T= z_{\rm IR}$. 

The $T$-induced  perturbations of $N$ are computed using suitable AdS Green functions with Neumann condition on $B$. The holographic fluid $T^{\mu\nu}_{\rm fluid}$ is then given by the general formula \eqref{eq:T_fluid_EFT}.

We find $\eta_{\mu\nu}T^{\mu\nu}_{\rm fluid}=0$ for all $r$. 
For  $r\ll z_0, z_{\rm IR}$, and defining $\Delta z= z_{\rm IR}-z_0$, we find 
\be
T^{\mu\nu}_{\rm fluid}= \begin{cases}
\frac{\mu}{(\Delta z)^{d}} \mathrm{diag}(d-1, 1, 1) ~~ {\rm if} ~~  r \ll \Delta z \\
\frac{\mu}{r^{d}} \mathrm{diag}(-1, 1, -\frac{2}{d-2}) ~~ {\rm if} ~~  r\gg \Delta z\,,  \label{eq:Tu_munu_point}
\end{cases}
\ee
where $\mu \propto m\ell$ through a $d$-dependent factor. 
Notice that \eqref{eq:Tu_munu_point} dictates that the holographic fluid behaves as radiation near the origin.

Remarkably, the above features reproduce those of the 
so-called CFT plasma ball reported in \cite{Emparan:2009dj}, which arises from an exact solution of a black hole lying on the IR brane in AdS$_4$, with $\Delta z = \ell$.  Our EFT approach correctly reproduces
the tracelessness of $T^{\mu\nu}_{\rm fluid}$, the $r$-dependence, the ratios for $\rho:P_r:P_\perp$ which are $2:1:1$  ($-1:1:-2$) at  small  (large) $r$, and the ratio of values  between large and small $r$.  

For higher $d$, although the existence of plasma balls is guaranteed by the arguments in  \cite{Aharony:2005bm}, no exact black hole solution is known. The power of the EFT approach is that it bypasses the need for an exact black hole solution (see Fig.\,\ref{fig:PPEFT}), and readily  provides a prediction for the profile of the  plasma ball in any $d$ through \eqref{eq:Tu_munu_point}. 

\section{Application 2: Speed of Sound in Arbitrary Holographic Fluids}

\begin{figure}[t]
    \centering
\includegraphics[width=1\linewidth,trim={0cm 7cm 0cm 4cm},clip]{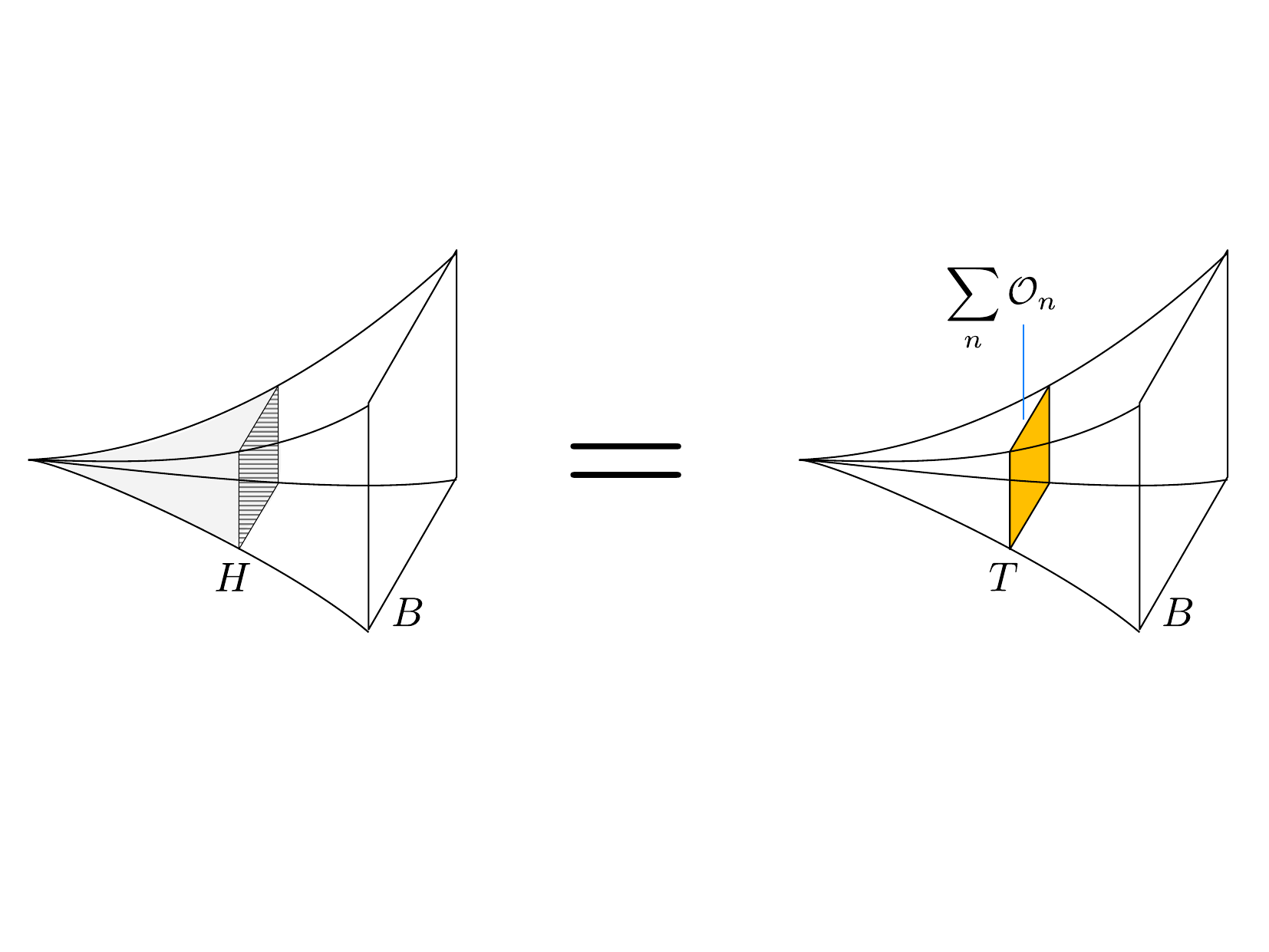}
         \caption{ \label{fig:SEFT}  \textbf{The sheet EFT for holographic fluids}. This is the planar version of Fig.\ref{fig:PPEFT}.   
    }
  \end{figure}

We consider  planar configurations at leading order in our EFT. This describes a planar bulk black hole with $z_h\ll z_0$, as pictured in Fig.\,\ref{fig:SEFT}. 
The effective source is a sheet with $T_{00} \propto \delta(z-z_T)$  and with $T_{zz}$ satisfying \eqref{eq:conservation1}.  

The deformations $\g,\phi$  vanish. The $\f,\s$ and $\zeta$ can be obtained for any warp factor $\A(z)$, using Green functions with vanishing spatial momentum. We then obtain  the $\rho$ and $P\equiv P_r=P_\perp$ of the holographic fluid using the general formula \eqref{eq:T_fluid_EFT}.

We find that the subsequent equation of state  of the arbitrary holographic fluid takes a remarkably simple form, 
\be 
\omega\equiv \frac{P}{\rho} =\frac{1}{d-1}\frac{\A''}{(\A')^2}\bigg|_{B}\,.
\label{eq:omega}
\ee

Furthermore, the speed of sound can be conveniently derived through the variation of the homogeneous $P$ and $\rho$ with respect to $z_0$. We obtain
\begin{align}
&v^2\equiv \frac{\partial P}{\partial \rho} =
\label{eq:v2} \\ & \frac{(d^2-1)\A'^4 \A''+2d\, \A'^2 \A''^2-\A''^3-(d-1)\A'^3 \A'''}{(d-1)\A'^2  ((d^2-1) \A'^4+2 \A'^2 \A'' -3 \A''^2+ \A'  \A''')} \bigg|_{B}\,. 
 \nonumber
\end{align}

The formulas \eqref{eq:omega} and  \eqref{eq:v2} provide a direct,  model-independent way to explore the holographic fluid properties as a function of the background geometry, keeping in mind the assumption $z_h\ll z_0$. 


\textit{Subsequent results.}

As an example of application, the general formula for the speed of sound  \eqref{eq:v2} provides a direct way to test the conjectured sound barrier,  $v^2\leq v^2|_{\rm AdS}=\frac{1}{d-1}$ (see e.g. \cite{Hohler:2009tv, Cherman:2009tw, Hoyos:2016cob}) as a function of the geometry. Considering a small deviation of the AdS background $\A(z)=\A_{\rm AdS}(z)+ \delta(z)+O(\delta^2)$, the deviation to the sound barrier $v^2=v^2_{\rm AdS}+ \Delta v^2$ reads 
\begin{equation}
    \Delta v^2 = \frac{2(d+1) z_0 \delta'+ (d+4) z_0^2 \delta''+z_0^3 \delta'''}{d(d-1)}\Bigg|_{B}\,.
    \label{eq:Deltav2}
\end{equation}

The sound barrier conjecture implies  $\Delta v^2<0$. Our formula  \eqref{eq:Deltav2} directly translates this condition into a  positivity bound holding for any  geometry. 


As another application, observe that the general formula \eqref{eq:v2} indicates that the speed of sound squared can be negative. In such a case,  small pressure fluctuations are tachyonic, signaling that the homogeneous planar configuration is dynamically unstable and must fragment into a less symmetric solution. 
We emphasize that no  thermodynamic considerations are needed to reach this conclusion. 

As a simple illustration,  for the class of warp factors ${\A(z)}=\lambda \log z$, $\lambda\in\mathbb{R}$, \eqref{eq:v2} simply gives $v^2=-\frac{1}{(d-1)\lambda}$, such that $v^2>0$ requires $\lambda<0$. 
However, a broad variety of well-motivated realizations of  such spacetimes exhibits $\lambda>0$. These realizations includes dilaton-gravity solutions (see e.g. \cite{Fichet:2023dju, Gursoy:2007cb,Gursoy:2007er}),  string theoretical constructions \cite{Perlmutter:2012he,Angius:2022aeq},  
and are  also  referred to as hyperscaling-violating metric in condensed matter  \cite{Huijse:2011ef}.  Our EFT approach readily proves that the planar black  holes in  backgrounds with $\lambda>0$, which are often used, are \textit{unstable} and must fragment (at least when $z_h\ll z_b$).


\section{Application 3: Holographic Love Numbers in AdS$_{d+1}$}

We next apply our EFT formalism  to the deformability properties of the planar black hole. We focus  on AdS$_{d+1}$ and consider the static tidal response of a planar black hole to a probe scalar field $\S$ with bulk mass $m^2=(\alpha^2- d^2/4)\ell^{-2}$, with $\alpha\in \mathbb{R}$. 

The gravitational tidal response of such black holes has been computed in \cite{Emparan:2017qxd} (see also \cite{Franzin:2024cah}). But, just like in  the EFT of spherical black holes \cite{Goldberger:2004jt, Goldberger:2005cd,Porto:2016pyg,Hui:2020xxx,Ivanov:2022hlo, Barbosa:2025uau, Kosmopoulos:2025rfj},  our EFT framework provides  both a gauge-invariant characterization of the tidal response and a convenient tool to use Love numbers for further predictions (see below). 

Focusing  on the $x^\mu$-independent tide for simplicity, we define the Love number $k^{(0)}$ through  the  response
\be
\S(z) = z^{d/2-\alpha}\left( 1+ k^{(0)} \left(\frac{z}{z_h}\right)^{2\alpha} \right)\,.
\ee
By direct calculation using the AdS$_{d+1}$ planar black hole spacetime, we find
\be
k^{(0)}= - \frac{\Gamma\left(1-\frac{\alpha}{d}\right)\Gamma^2\left(\frac{1}{2}+\frac{\alpha}{d}\right)}{\Gamma\left(1+\frac{\alpha}{d}\right)\Gamma\left(\frac{1}{2}-\frac{\alpha}{d}\right)}\,. \label{eq:k0_BH}
\ee

We now show that, as written in \eqref{eq:S_T} and pictured in Fig.\,\ref{fig:SEFT} this property can be captured by a quadratic effective operator placed on  $T$ (with $z_T=z_h$),
\be
S_T \supset \int d^Dx\sqrt{\hat g} \lambda^{(0)} {\cal O}^{(0)} \delta(z-z_h)\,,\quad\quad {\cal O}^{(0)} =\frac{\S^2 }{2} \,. \label{eq:O_EFT}
\ee
 Given a source $\S_0$ on the boundary, the tidal response of the sheet takes the form
\be
\S(z_0)=\S_0 + \lambda^{(0)}\sqrt{\hat g}_h G_D(z,z_h) \S_0(z_h)\,,
\label{eq:s_EFT}
\ee
where  $G_D$ is the Dirichlet propagator, and  $s_0(z_h)=s_0 K(z_h)$ with  $K(z)=\left(\frac{z}{z_0}\right)^{d/2-\alpha}$ the amputated boundary-to-bulk propagator at zero momentum. 
Putting the explicit expression for $G_D$, we find that the behavior of \eqref{eq:s_EFT} matches the curved space prediction
 \eqref{eq:k0_BH}. The  $\lambda^{(0)}$-dependent coefficient can thus be identified with $k^{(0)}$. We find \be \lambda^{(0)} = \frac{2\alpha z_h}{\ell^2} k^{(0)}\,. 
\label{eq:lambda}
\ee

This is the EFT  matching. It can be iterated order-by-order to build the tower of higher-derivative operators ${\cal O}^{(n)} =\frac{1 }{2} \S(\partial_\mu \partial^\mu)^n \S $. Here we focused on  $n=0$.  

\textit{Subsequent results.}

Having captured the quadratic response of the black hole to the probe scalar into an effective Lagrangian, we can then use this effective Lagrangian for further applications. In particular, we can readily compute the
correction to the scalar propagator, which is dressed by insertions of ${\cal O}^{(0)}$.  This in turn induces a  deformation in the dual CFT.   

To compute the deformation of the dual theory, we simply have to plug $\S_0 K$ into the fundamental action, that includes the quadratic operator ${\cal O}^{(0)}$. The resulting piece of the holographic action corresponds to a boundary mass term, 
\be
\Gamma_{\rm holo} \supset \int d^dx \sqrt{ \hat g_0}  \frac{\Delta m^2}{2} 
\S_0^2 \,,\quad  \Delta m^2 = K(z_h)^2 \lambda^{(0)} \,. \label{eq:m_th}
\ee

Since it originates from the planar black hole, $\Delta m^2$ can be interpreted as a thermal mass term in the dual theory. 
There are then two possibilities. 
In the  ``$\Delta_+$'' version of AdS/CFT, valid for any $\Delta\geq \frac{d-2}{2}$,  $\S_0$ is identified as a dynamical source field coupled to a primary CFT operator
 ${\cal O}_\Delta$  with dimension $\Delta=\frac{d}{2}+\alpha$. $\Delta m^2$ then plays the role of a CFT-induced thermal mass for the field $s_0$.

Conversely, in the more restricted  ``$\Delta_-$'' version of AdS/CFT, valid for $\frac{d}{2} \geq \Delta \geq \frac{d-2}{2}$,  $\S_0$ is identified as the CFT operator itself, denoted as $\tilde {\cal O}_{\Delta} \equiv  {\cal O}_{d-\Delta}$. In this case, $\Delta m^2$ is the coefficient of a {\it double-trace deformation} of the CFT \cite{Klebanov:1999tb,Witten:2001ua,Porrati:2016lzr}, here induced thermally. Choosing  unit normalization for the two-point correlator of $\tilde   {\cal O}_\Delta$, and using  \eqref{eq:k0_BH}, \eqref{eq:lambda}, \eqref{eq:m_th},  
we obtain that 
the coefficient of the double trace operator \be \Gamma_{\rm holo} = \Gamma_{\rm CFT} - \frac{1}{2} \xi_\Delta  \int d^d x \sqrt{\hat g_0}\, \tilde {\cal O}^2_\Delta \, \label{eq:DTD} \ee is 
\be
 \xi_\Delta =  
 \frac{ \Gamma(d-\Delta) \Gamma^2(\frac{\Delta}{d} )  \Gamma(\frac{3}{2}-\frac{\Delta}{d}) } {\pi^{d/2} \Gamma(\frac{d}{2}-\Delta) \Gamma(\frac{\Delta}{d}+\frac{1}{2}) \Gamma(\frac{1}{2}-\frac{\Delta}{d})} \frac{ z_h^{2d-2\Delta +1}}{\ell z_0^d}  \,. 
\ee
 This thermal double-trace deformation  can be viewed a consequence of the  presence  of $T_{\mu\nu}$ in the OPE of ${\cal O} \times {\cal O}$. 
This result realizes concretely the holographic picture of thermal CFT correlators sketched in \cite{Iliesiu:2018fao}. See also
\cite{Berenstein:2022nlj, David:2022nfn,Kakkar:2026czr,Grassi:2026ekz,Liu:2026luf, Singhi:2026xbc,Arnaudo:2026hvn} for recent developments.





\section{Summary}

We have applied the principles of black hole EFT to holography.  This provides a computational toolkit to explore the non-dissipative properties of holographic fluids.
The black hole EFT of holographic fluids can be used to derive properties of the  fluid given a black hole solution, but also to infer properties of the bulk black hole itself. We have presented three concrete applications illustrating these uses, that each yield clear-cut physical results. 

The results include: 
\textit{i)} A prediction for the profile of plasma balls in holographic CFT with arbitrary dimension. 
\textit{ii)} A general formula for the speed of sound for arbitrary holographic fluids. It yields a bound on geometries satisfying the sound barrier, and a proof of 
the dynamical instability of planar black holes in certain backgrounds. 
\textit{iii)} A  derivation of holographic Love numbers and their EFT matching in $AdS_{d+1}$. The resulting EFT then predicts the thermally-induced   deformations of the dual CFT.

\section*{acknowledgments}

We would like to thank Eugenio Megias, Horatiu Nastase and Mariano Quiros  for useful discussions and comments. The work of
S. B. and S. F. is supported by the São Paulo
Research Foundation (FAPESP), under respectively
Grants No. 2025/05571-3, No. 2022/15878-0, and
No. 2025/27083-0.  

\noindent {\textbf{AI Disclaimer}:} 
No AI assistant was used for any  aspect of this work, including  for language editing, scientific content of the text,    calculations, figures, or bibliography.

\bibliographystyle{apsrev4-1}
\bibliography{biblio}

\end{document}